\documentclass[a4paper,11pt]{article}
\usepackage{pos}
\usepackage{hyperref}
\usepackage{lineno}
\title{Overview of rare heavy-flavour decays at CMS}

\author*[a]{Georgios Melachroinos}

\onbehalf{for the CMS Collaboration}

\affiliation[a]{National and Kapodistrian University of Athens,\\
Panepistimiopolis, 15771 Ilissia, Athens, Greece}

\emailAdd{georgios.melachroinos@cern.ch}

\abstract{Rare decays provide sensitive probes of the Standard Model (SM). Processes involving flavor-changing neutral currents (FCNCs), which are forbidden at tree level in the SM, as well as helicity-suppressed transitions and processes governed by small couplings, can potentially receive sizable relative contributions from particles or interactions beyond the SM. Measurements of these decays therefore complement direct searches for new particles and provide information on strong-interaction dynamics, hadronic form factors, and CP-violating effects. The CMS experiment~\cite{CMS1,CMS2} has developed a broad program of flavor-physics measurements that benefits from its excellent muon performance, high-precision charged-particle tracking, and efficient trigger system. During Run 3 of the CERN LHC, an inclusive dimuon trigger~\cite{trigger} collected events containing dimuon pairs with invariant masses below 8.5 GeV. The resulting data samples give access to a wide range of rare processes and enable CMS to perform stringent searches for highly suppressed decays and measurements with substantially improved statistical precision.
}

\FullConference{43rd International Conference on High Energy Physics (ICHEP 2026)\\
30 July  to 5 August, 2026\\
Natal, Brazil\\}

\begin{document}
\maketitle

\section{Introduction}

Rare decays provide sensitive probes of the Standard Model (SM). Processes involving flavor-changing neutral currents (FCNCs), which are forbidden at tree level in the SM, as well as helicity-suppressed transitions and processes governed by small couplings, can potentially receive sizable relative contributions from particles or interactions beyond the SM. Measurements of these decays therefore complement direct searches for new particles and provide information on strong-interaction dynamics, hadronic form factors, and CP-violating effects. The CMS experiment~\cite{CMS1,CMS2} has developed a broad program of flavor-physics measurements that benefits from its excellent muon performance, high-precision charged-particle tracking, and efficient trigger system. During Run~3 of the CERN LHC, an inclusive dimuon trigger~\cite{trigger} collected events containing dimuon pairs with invariant masses below 8.5 GeV. The resulting data samples give access to a wide range of rare processes and enable CMS to perform stringent searches for highly suppressed decays and measurements with substantially improved statistical precision.

\section{Simultaneous differential branching fraction and isospin asymmetry measurements of rare \texorpdfstring{$b\to s\mu^{+}\mu^{-}$}{btosmumu} decays with 2022--2024 data}

In the SM, rare processes mediated by the FCNC transition $b\to s\mu^{+}\mu^{-}$ are forbidden at tree level. Instead, they proceed through electroweak penguin and box diagrams, leading to branching fractions of $\mathcal{O}(10^{-7})$ for the exclusive modes considered here. Measurements of the differential branching fractions of several $b\to s\mu^{+}\mu^{-}$ decay modes as functions of $q^{2}=m^{2}(\mu^{+}\mu^{-})$ have yielded values below some SM predictions~\cite{LHCb1,RK,phi}. These decays are described by an effective Hamiltonian expressed as a sum of local operators multiplied by Wilson coefficients~\cite{Blake:2016olu}. Contributions from physics beyond the SM could modify these coefficients or introduce additional operators, thereby affecting branching fractions and angular observables

Using data collected from 2022 to 2024, CMS has studied six rare b-flavored hadron decays of the form $X_{b}\to Y_{s}\mu^{+}\mu^{-}$~\cite{CMS-PAS-BPH-24-005}: $B^{+}\to K^{+}\mu^{+}\mu^{-}$, $B^{+}\to K^{*+}\mu^{+}\mu^{-}$, $B^{0}\to K_{\mathrm{S}}^{0}\mu^{+}\mu^{-}$, $B^{0}\to K^{*0}\mu^{+}\mu^{-}$, $B_{s}^{0}\to \phi\mu^{+}\mu^{-}$, and $\Lambda_{b}^{0}\to \Lambda^{0}\mu^{+}\mu^{-}$. All six modes proceed through the same underlying $b\to s\mu^{+}\mu^{-}$ transition. Charge-conjugate modes are implied throughout. In a given $q^{2}$ interval, the differential branching fraction is determined according to Eq.~\ref{eq:definition}: 

\begin{equation} \label{eq:definition}
    \frac{d\mathcal{B}}{dq^{2}}\Bigg|^{q^{2}_{max}} _{q^{2}_{min}} = \frac{N(X_b\to Y_{s}\mu^{+}\mu^{-})}{N(X_{b}\to J/\psi Y_{s})} \times \frac{\varepsilon(N(X_{b}\to J/\psi Y_{s})}{\varepsilon(X_b\to Y_{s}\mu^{+}\mu^{-})} \times \frac{\mathcal{B}(X_{b}\to J/\psi Y_{s})}{q^{2}_{max}-q^{2}_{min}}.
\end{equation}

\begin{figure}[ht]
	\centering
    \makebox[\textwidth][c]{
        \includegraphics[width=0.35\textwidth]
        {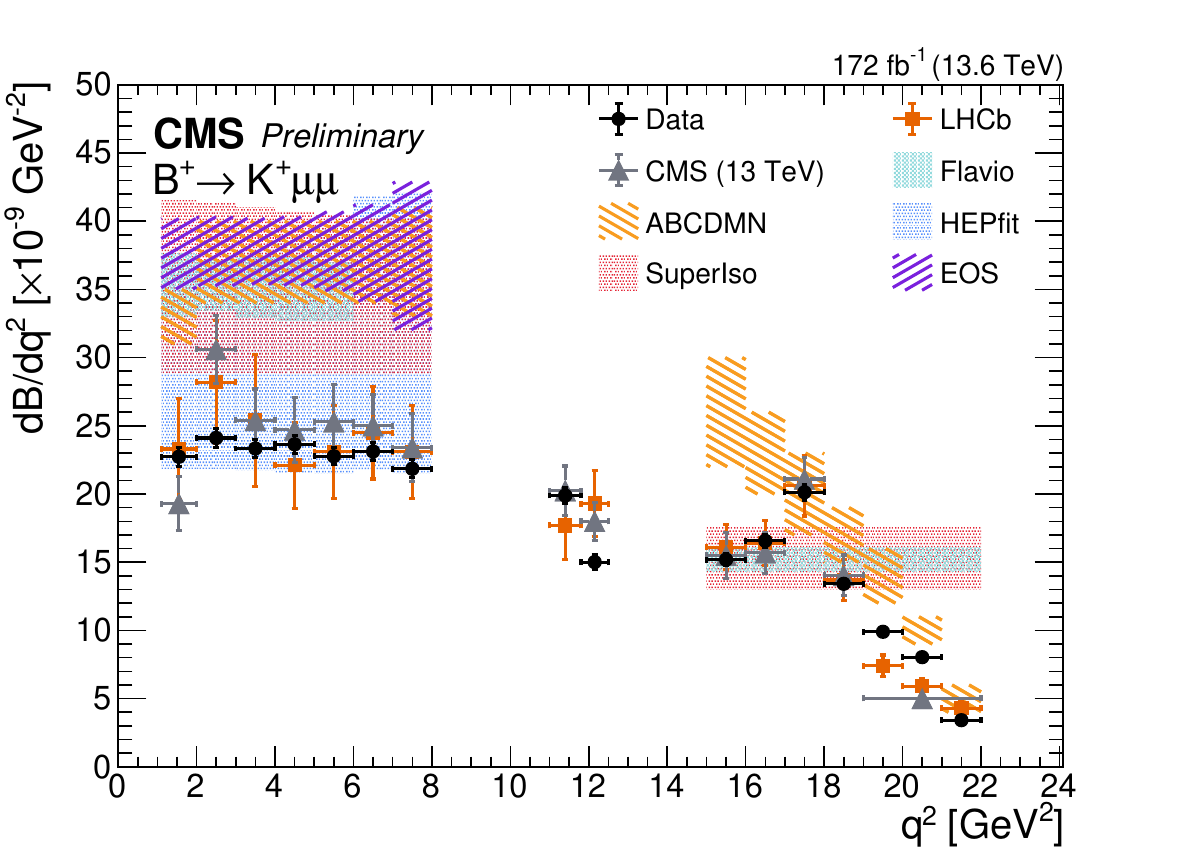}
        \hspace{-0.025\textwidth}%
        \includegraphics[width=0.35\textwidth]
        {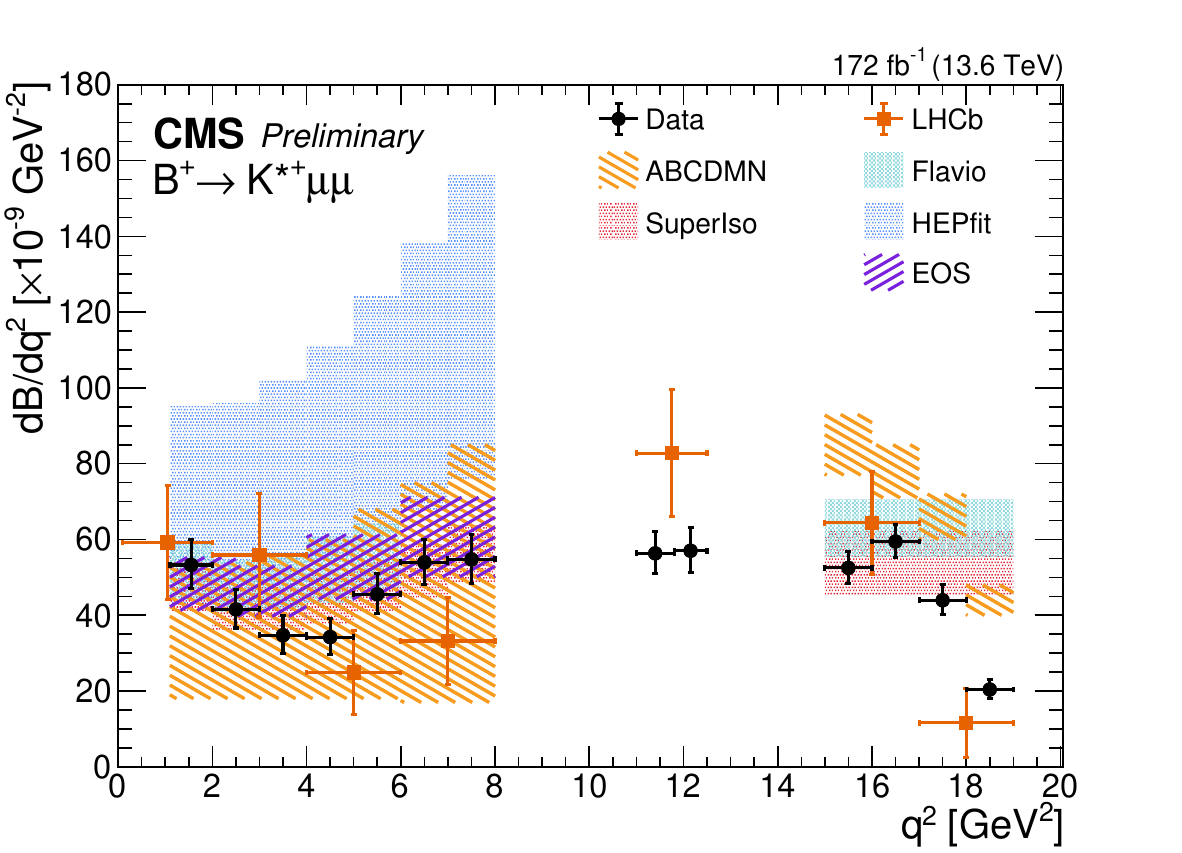}%
        \hspace{-0.025\textwidth}%
        \includegraphics[width=0.35\textwidth]
        {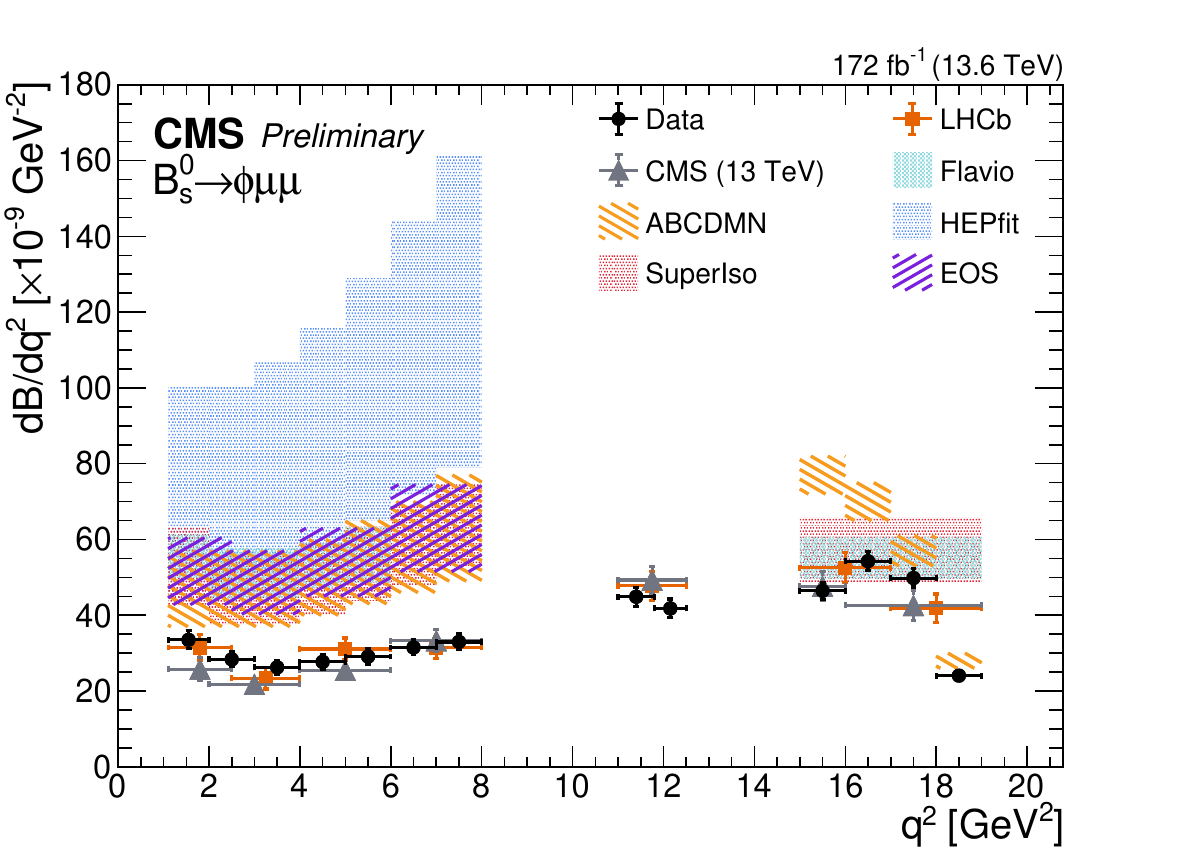}%
    }
    \makebox[\textwidth][c]{
        \includegraphics[width=0.35\textwidth]
        {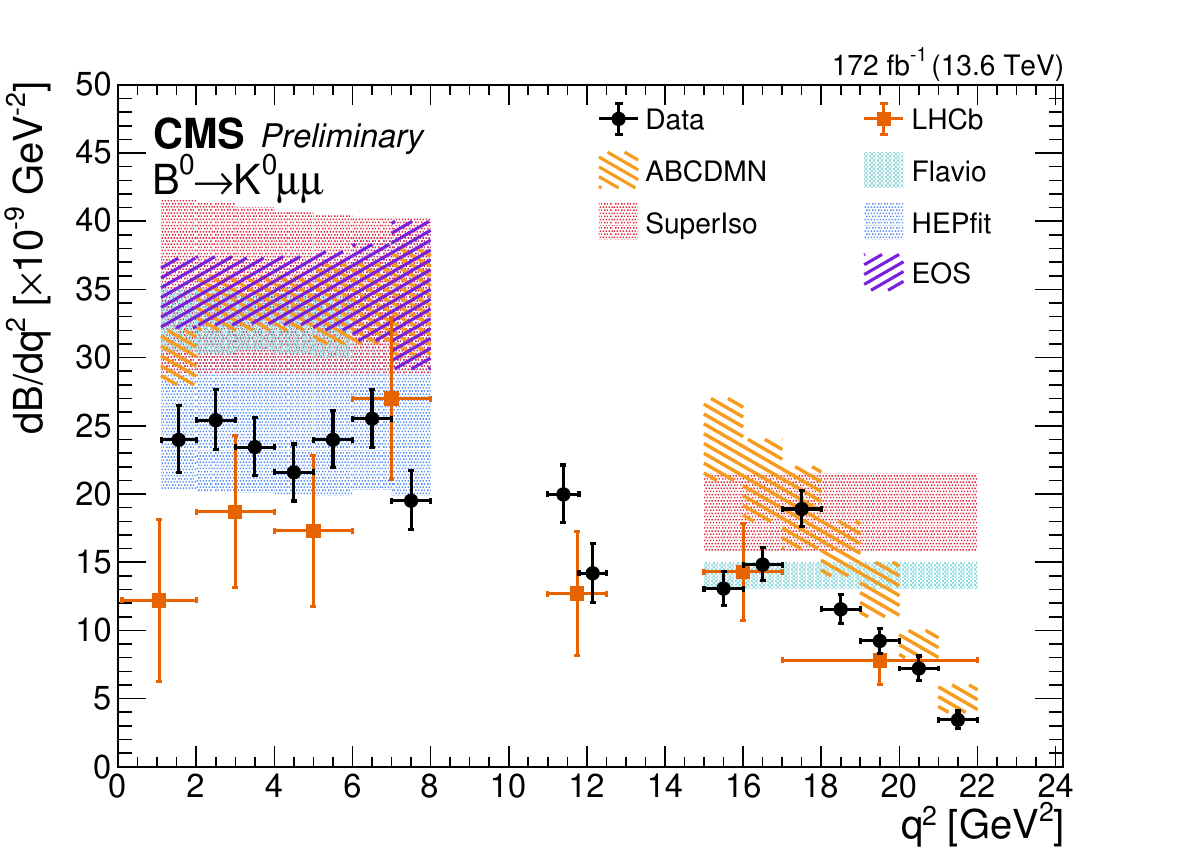}
        \hspace{-0.025\textwidth}%
        \includegraphics[width=0.35\textwidth]
        {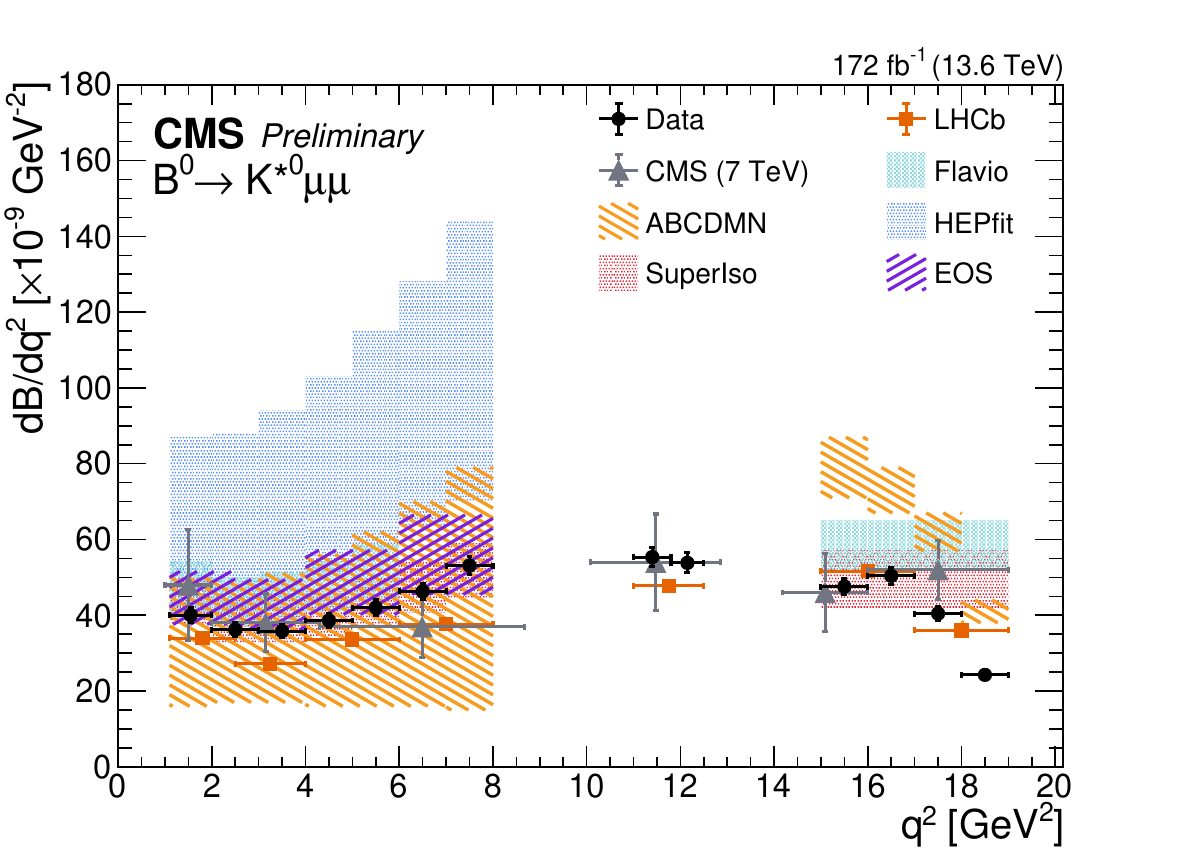}%
        \hspace{-0.025\textwidth}%
        \includegraphics[width=0.35\textwidth]
        {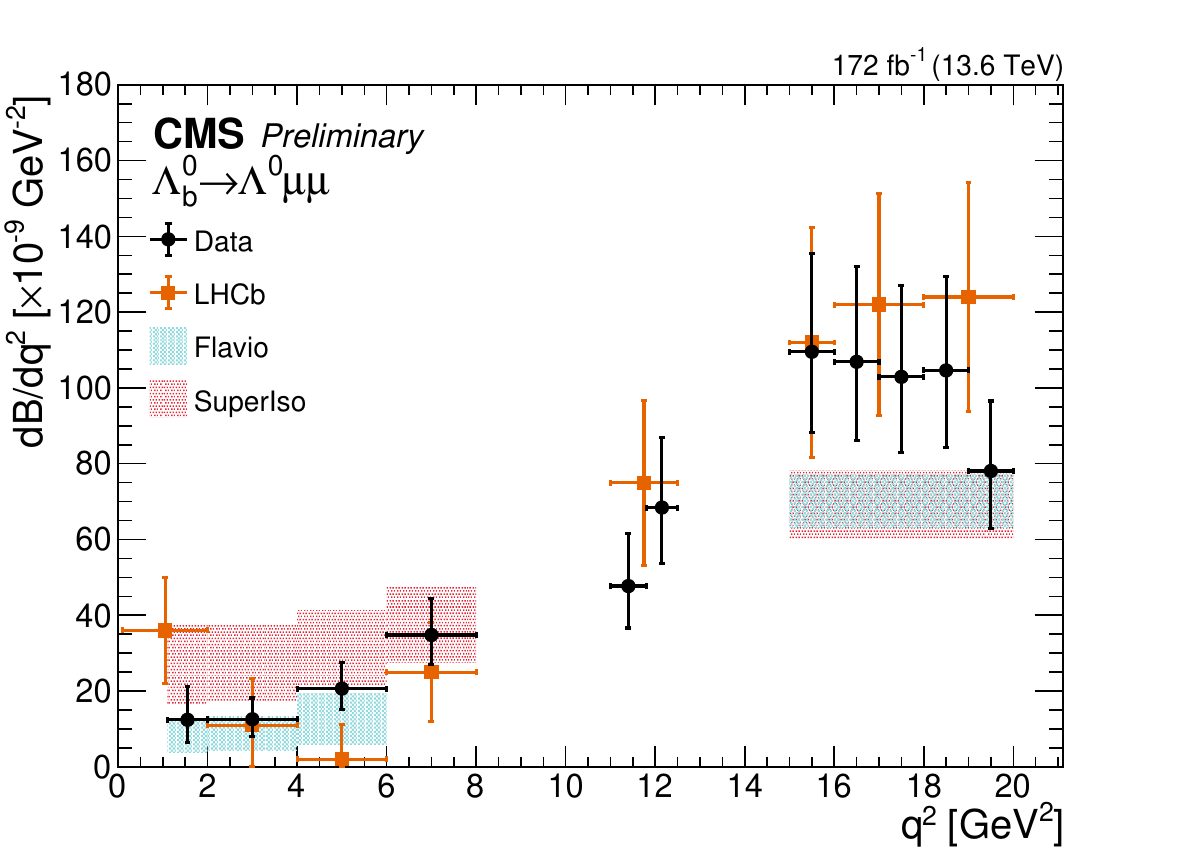}%
    }    
	\caption{Measured differential branching fractions compared with theoretical predictions for $B^{+}\to K^{+}\mu^{+}\mu^{-}$ in upper left panel, $B^{0}\to K^{0}\mu^{+}\mu^{-}$ in lower left, $B^{+}\to K^{*+}\mu^{+}\mu^{-}$ in upper center, $B^{0}\to K^{*0}\mu^{+}\mu^{-}$ in lower center, $B_{s}^{0}\to \phi\mu^{+}\mu^{-}$ in upper right and $\Lambda_{b}^{0}\to\Lambda\mu^{+}\mu^{-}$ in lower right. Figures from Ref.~\cite{CMS-PAS-BPH-24-005}.
	\label{fig:diff_result}}
\end{figure}

Each measurement is normalized to the corresponding $X_b\to J/\psi(\to\mu^{+}\mu^{-})Y_s$ decay, to reduce several experimental systematic uncertainties. The first factor in Eq.~\ref{eq:definition} is the ratio of the signal and normalization yields obtained from fits to the corresponding invariant mass distributions. The second factor is the ratio of the efficiencies for the signal and normalization processes, evaluated using simulated events and corrected for differences between data and simulation. The last factor contains branching fractions provided by the Particle Data Group (PDG)~\cite{PDG}. The six channels and their normalization modes are included in a single simultaneous fit. In this fit, the yields of peaking and partially reconstructed backgrounds in one channel are related to the yields of the corresponding fully reconstructed modes in data, with the required efficiency ratios obtained from simulation. This strategy treats correlated backgrounds and systematic uncertainties consistently across the channels and reduces the reliance on external branching-fraction constraints. The measured differential branching fractions are shown in Fig.~\ref{fig:diff_result} superimposed with theoretical predictions from Flavio, EOS, HEPfit, ABCDMN and Superiso~\cite{theory_packages}. 

The measurements for the pseudoscalar $K^{+}$ and $K_{\mathrm{S}}^{0}$ modes lie near the edges of the theory bands, whereas those for the vector $K^{*+}$ and $K^{*0}$ modes are generally closer to the predictions. The measured $B_{s}^{0}\to\phi\mu^{+}\mu^{-}$ differential branching fraction lies below the displayed predictions, consistent with the trend observed in previous LHCb and CMS measurements, but with smaller uncertainties. The $\Lambda_{b}^{0}\to\Lambda^{0}\mu^{+}\mu^{-}$ measurement has the smallest signal sample among the six channels. All results are compatible with previous measurements by LHCb and CMS~\cite{LHCb1,RK,phi}.

In addition to the differential branching fractions, the CP-averaged isospin asymmetries $A_{I}(q^{2})$ are measured for the pseudoscalar $B\to K\mu^{+}\mu^{-}$ and vector $B\to K^{*}\mu^{+}\mu^{-}$ decays: 

\begin{equation} \label{eq:AI_definition}
	A_{I}(q^{2}) = 
    \frac{\frac{dB (B^{0}\to K^{(*)0}\mu^{+}\mu^{-})}{dq^{2}} - \frac{\tau_{B^{0}}}{\tau_{B^{+}}}\frac{d\mathcal{B} (B^{+}\to K^{(*)+}\mu^{+}\mu^{-})}{dq^{2}}}{\frac{d\mathcal{B} (B^{0}\to K^{(*)0}\mu^{+}\mu^{-})}{dq^{2}} + \frac{\tau_{B^{0}}}{\tau_{B^{+}}}\frac{dB (B^{+}\to K^{(*)+}\mu^{+}\mu^{-})}{dq^{2}}}.
\end{equation}

\begin{figure}[ht]
    \centering
    \makebox[\textwidth][c]{%
        \includegraphics[width=0.35\textwidth]
        {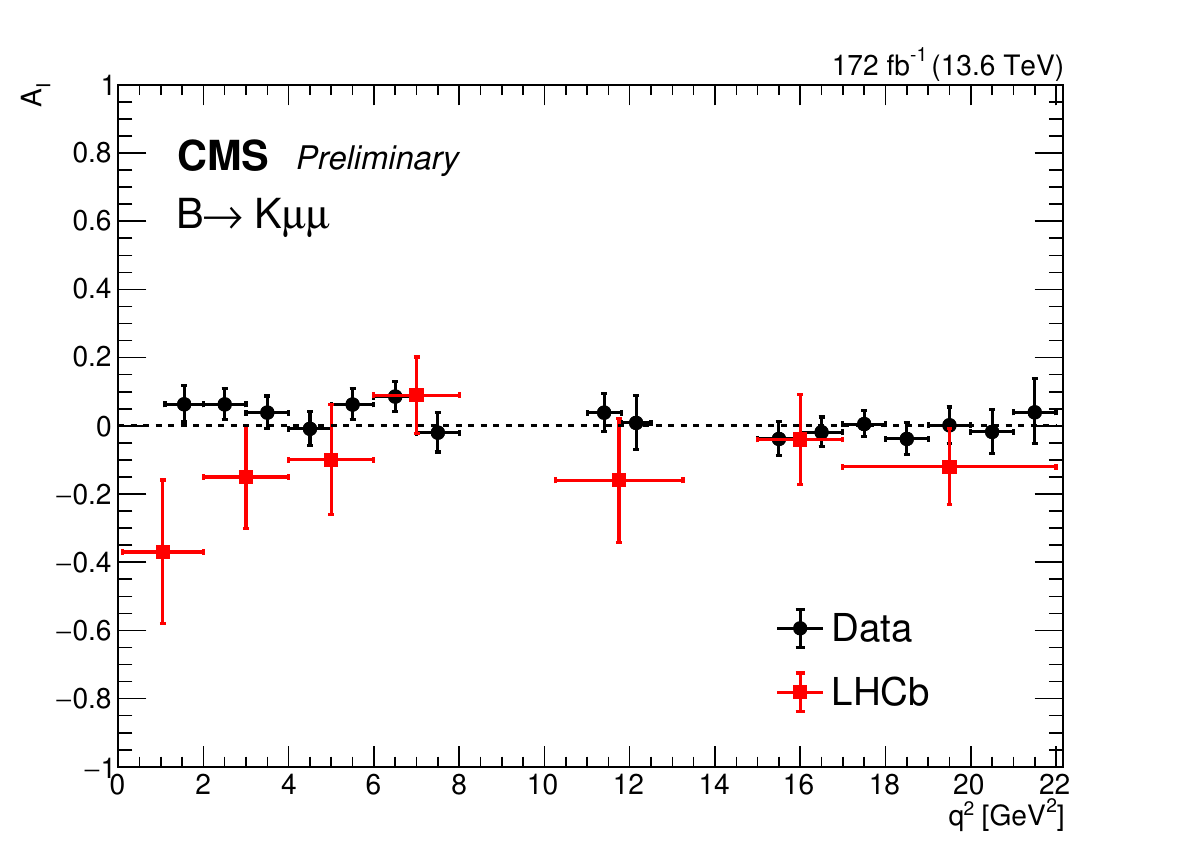}%
        \hspace{-0.025\textwidth}%
        \includegraphics[width=0.35\textwidth]
        {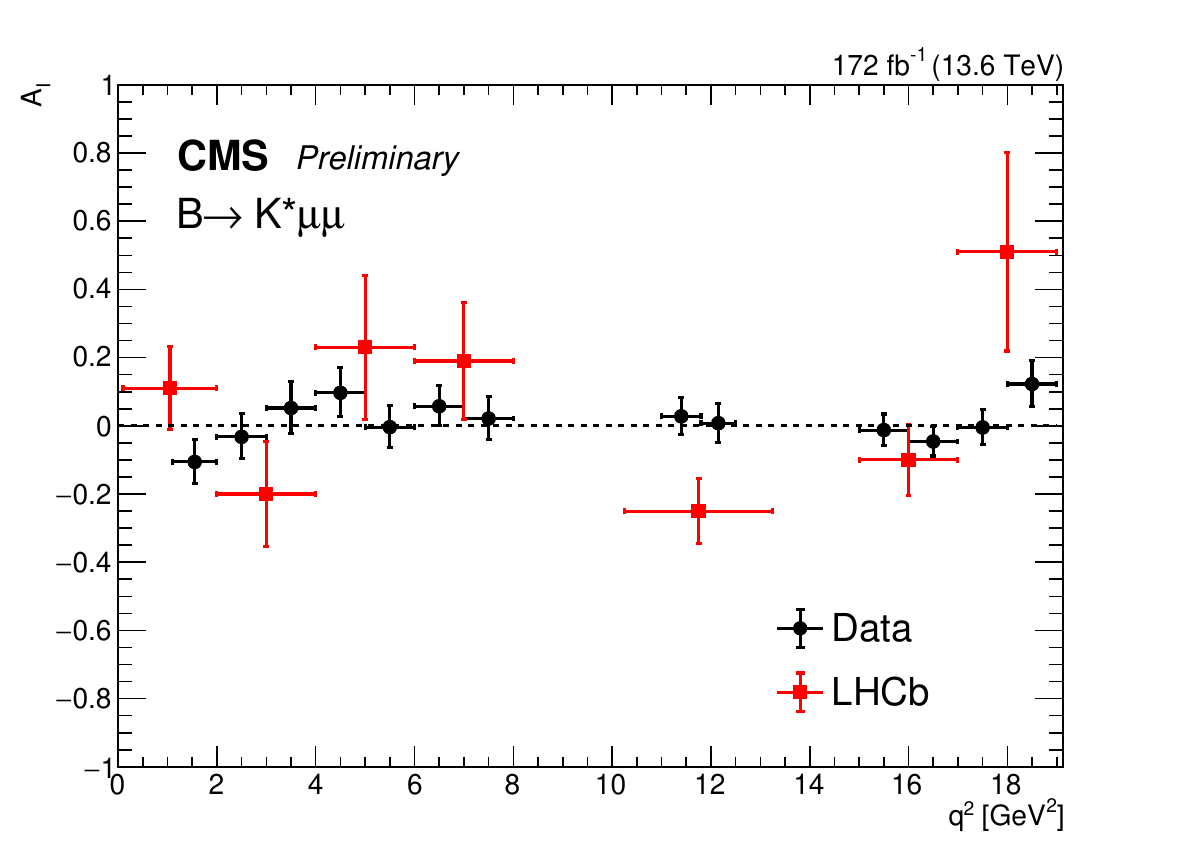}%
        \hspace{-0.025\textwidth}%
        \includegraphics[width=0.35\textwidth]
        {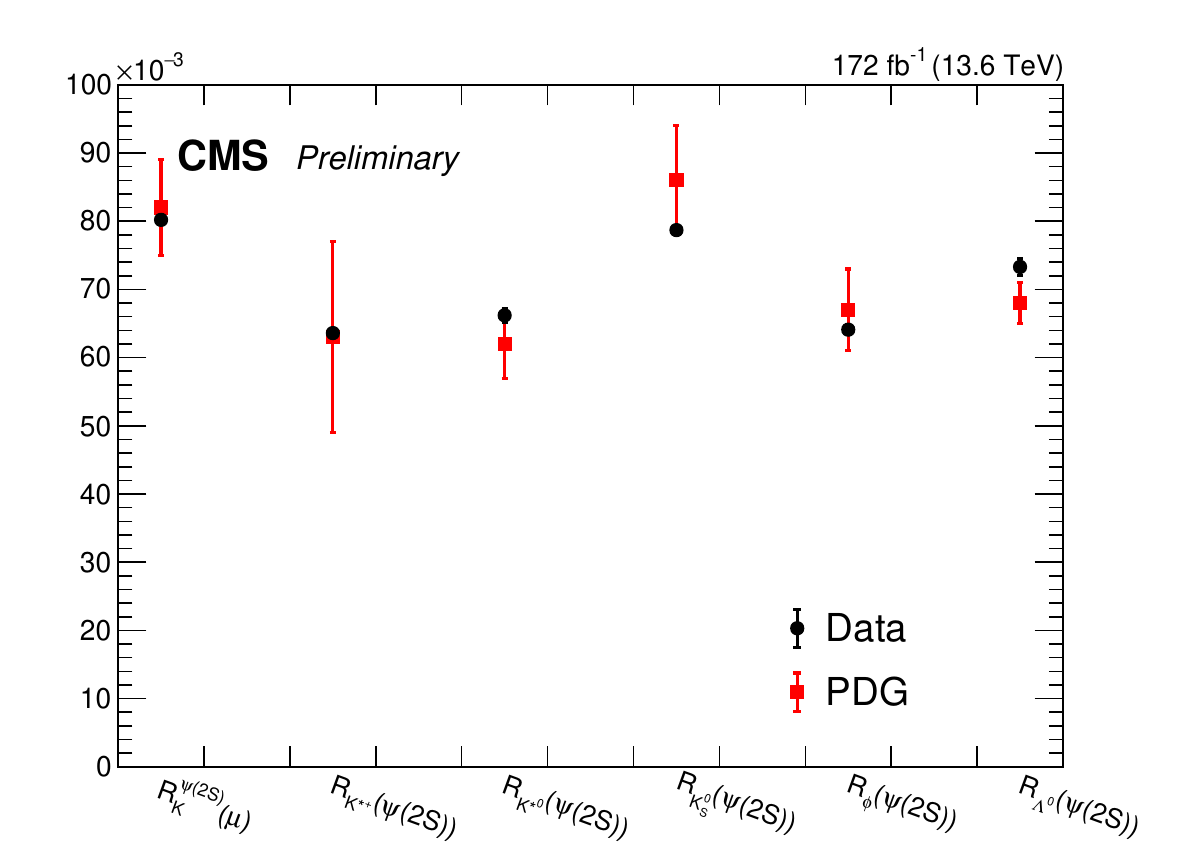}%
    }
    \caption{CP-averaged isospin asymmetries measured as functions of $q^{2}$ for the $B\to K\mu^{+}\mu^{-}$ (left) and $B\to K^{*}\mu^{+}\mu^{-}$ (center) decay modes. Ratios of branching fractions involving the $\psi(2S)$ and $J/\psi$ resonances (right). Figures from Ref.~\cite{CMS-PAS-BPH-24-005}.}
    \label{fig:iso_result}
\end{figure}

The results, shown in Fig.~\ref{fig:iso_result} (left and center), are compatible with zero, as expected in the SM.

The $X_{b}\to\psi(2S)Y_{s}$ and $X_{b}\to J/\psi Y_{s}$ decay modes are used to measure the branching fraction ratios $\mathcal{R}_{Y_s}(\psi(2S))$, in Eq.~\ref{eq:rx_psi2S}. The measurements, including both statistical and systematic uncertainties, are compared with the corresponding PDG world averages~\cite{PDG} in Fig.~\ref{fig:iso_result} (right).

\begin{equation}\label{eq:rx_psi2S}
    \mathcal{R}_{Y_{s}}(\psi(2S)) = \frac{\mathcal{B}(X_{b}\to\psi(2S) Y_{s})}{\mathcal{B}(X_{b}\to J/\psi Y_{s})} =
    \frac{N(X_{b}\to \psi(2S) Y_{s})}{N(X_{b}\to J/\psi Y_{s})} \times \frac{\varepsilon(X_{b}\to J/\psi Y_{s})}{\varepsilon(X_{b}\to \psi(2S) Y_{s})}
\end{equation}

\section{Observation of \texorpdfstring{$\eta\to 2\mu2\pi$}{EtaTo2Mu2Pi} and improved measurement of the branching fraction for \texorpdfstring{$\eta\to 4\mu$}{EtaTo4Mu}}

\begin{figure}[ht]
	\centering
	\begin{tabular}{cc}
	\includegraphics[width=0.4\textwidth]{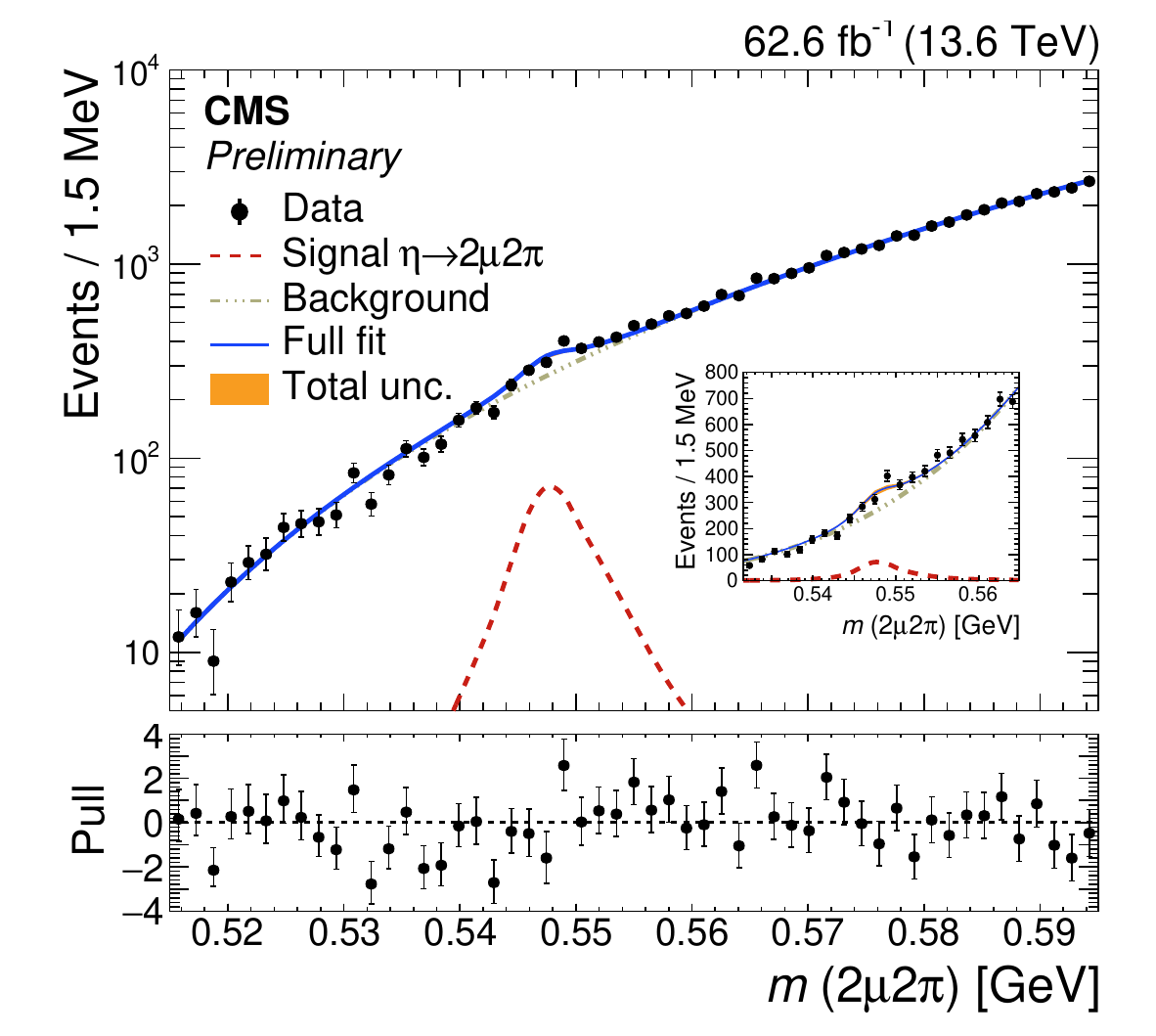} &
	\includegraphics[width=0.4\textwidth]{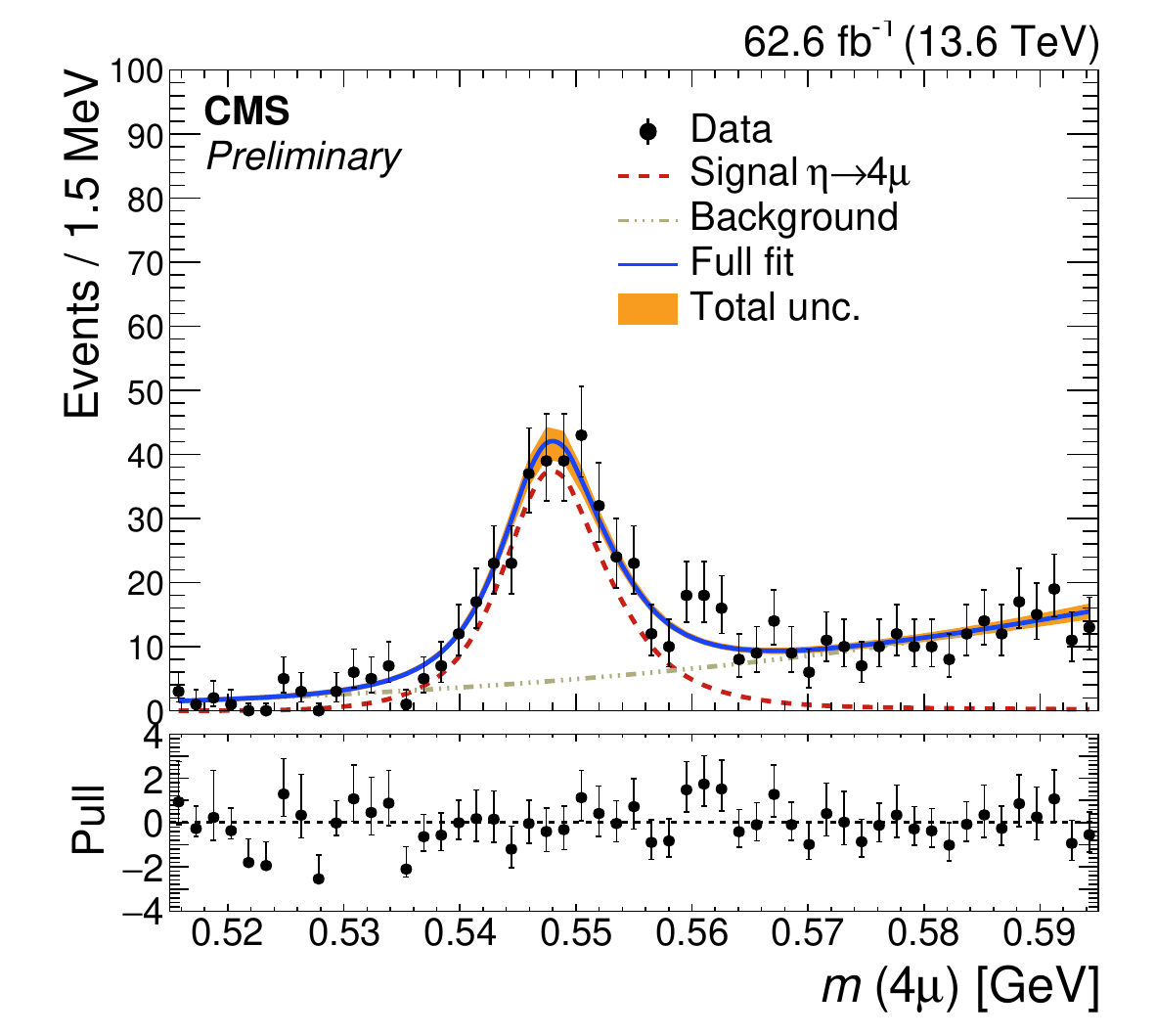}  \\
 	\end{tabular}
	\caption{Fits to the invariant mass distributions of the $\eta\to 2\mu 2\pi$ (left) and $\eta\to 4\mu$ (right) candidates. Figures from Ref.~\cite{CMS-PAS-BPH-26-004}.
	\label{fig:eta_masses}}
\end{figure}

The CMS rare-decay program extends beyond beauty hadrons. Rare $\eta$-meson decays probe low-energy quantum chromodynamics and constrain pseudoscalar form factors, including those relevant to hadronic contributions to the anomalous magnetic moment of the muon. Deviations from SM predictions could also indicate contributions from hypothetical particles such as dark photons, hidden gauge bosons, light Higgs bosons, or axion-like particles. Experimentally, these decays are challenging because the low mass of the $\eta$ meson results in highly collimated decay products. Moreover, modes containing muons have branching fractions approximately two orders of magnitude smaller than analogous electron modes and have consequently been measured less precisely~\cite{PDG}. CMS reports the first observation of $\eta\to\mu^{+}\mu^{-}\pi^{+}\pi^{-}$ using data collected in 2022 and 2023~\cite{CMS-PAS-BPH-26-004}. The branching fraction of this decay is measured relative to that of $\eta\to\mu^{+}\mu^{-}$, and the observed significance is 6.2 standard deviations. The same dataset is used to measure the $\eta\to4\mu$ branching fraction, reducing its uncertainty by 60\% relative to the previous measurement. The corresponding invariant mass distributions are shown in Fig.~\ref{fig:eta_masses}.

The measured ratios of branching fractions are $\mathcal{B}(\eta\to 2\mu 2\pi) / \mathcal{B}(\eta\to 2\mu) = (2.89 \pm 0.48 (\mathrm{stat})^{+0.42}_{-0.29} (\mathrm{syst})) \times 10^{-3}$ and $\mathcal{B}(\eta\to 4\mu) / \mathcal{B}(\eta\to 2\mu) = (0.86 \pm 0.06 (\mathrm{stat})^{+0.09}_{-0.08} (\mathrm{syst})) \times 10^{-3}$.

\section{Search for the rare decay \texorpdfstring{$K^{0}_{s}\to\mu^{+}\mu^{-}$}{KshortToMuMu} in proton-proton collisions at \texorpdfstring{$\sqrt{s}=$}{sqrt(s)=}13.6 TeV}

\begin{figure}[ht]
	\centering
	\begin{tabular}{c}
	\includegraphics[width=0.45\textwidth]{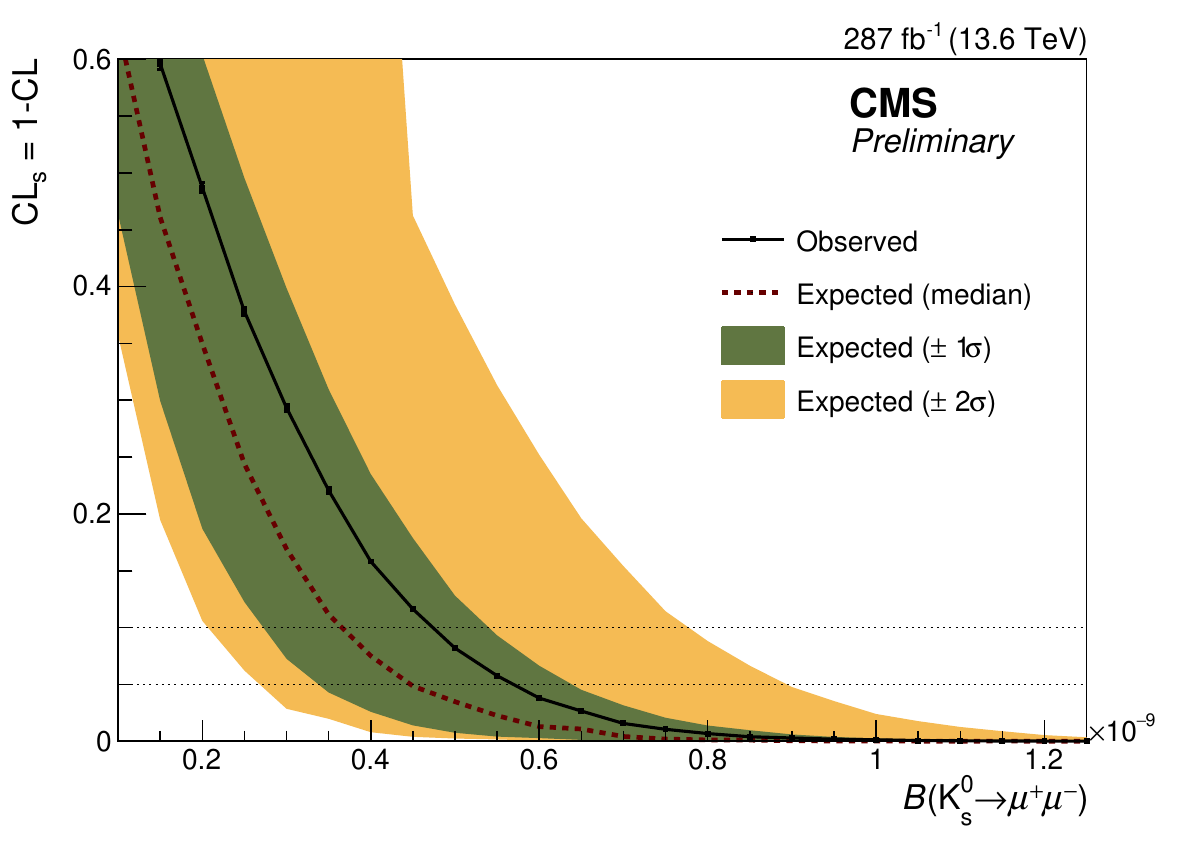}  \\
 	\end{tabular}
	\caption{Observed and expected upper limits on the branching fraction of $K_{\mathrm{S}}^{0}\to\mu^{+}\mu^{-}$ obtained using the $\mathrm{CL}_{s}$ method. Figure from Ref.~\cite{CMS-PAS-BPH-25-005}.
	\label{fig:KshortMuMu}}
\end{figure}

The decay $K^0_{\mathrm{S}}\to\mu^+\mu^-$ proceeds through a FCNC transition and is highly suppressed in the SM. Its amplitude is dominated by long-distance contributions, while the time-dependent interference between the $K^0_{\mathrm{S}}$ and $K^0_{\mathrm{L}}$ amplitudes may provide access to CP-violating observables. The SM branching fraction is predicted to be of $\mathcal{O}(10^{-12})$, approximately two orders of magnitude below the most stringent experimental limit~\cite{PDG}. Using data recorded from 2022 to 2025, CMS observes no significant excess in the dimuon invariant mass distribution and sets the second-most stringent limit on this decay to date~\cite{CMS-PAS-BPH-25-005}. The upper limits on $\mathcal{B}(K_{\mathrm{S}}^{0}\to\mu^{+}\mu^{-})$, obtained using the $\mathrm{CL}_{s}$ method at 90 and 95\% confidence levels (CL), respectively, are $\mathcal{B}(K_{s}^{0}\to\mu^{+}\mu^{-}) < 4.6(5.5) \times 10^{-10}$ at 90(95)\%, as shown in Fig.~\ref{fig:KshortMuMu}.

This result provides an independent probe of FCNC processes in the strange sector and constitutes the first CMS search for this decay. It is also among the first CMS results to use data collected in 2025. Dedicated studies of the dimuon and two-track reconstruction efficiencies improved the understanding of tracker performance during 2024 and 2025. Since the observed limit remains approximately two orders of magnitude above the SM prediction, substantial room for improvements remains in trigger thresholds, reconstruction efficiency, and invariant-mass resolution.

\section{Outlook}
The large data samples collected during Run 3, together with improvements in triggering, reconstruction, and analysis techniques, enable CMS to perform increasingly stringent tests of the SM in the beauty, light-meson, and strange sectors. The $d\mathcal{B}/dq^{2}$ measurements presented here will provide valuable input to global effective field theory analyses and determinations of the relevant Wilson coefficients. The rare $\eta$-meson measurements constrain pseudoscalar transition form factors and hadronic effects relevant to the anomalous magnetic moment of the muon. Finally, the first CMS search for $K_{\mathrm{S}}^{0}\to\mu^{+}\mu^{-}$ establishes the feasibility of this measurement and identifies opportunities for improved sensitivity. These results provide a strong foundation for an expanded program of precision flavor measurements during the high-luminosity phase of the LHC.

\end{document}